\documentclass[superscriptaddress, twocolumn,amsmath, amssymb, aps, pra]{revtex4-2}

\usepackage{upgreek} 

\newcommand{\cmi}[0]{cm$^{-1}$}
\newcommand{\ket}[1]{|#1\rangle} 
\newcommand{\bra}[1]{\langle#1|} 
\newcommand{\CG}[6]{C^{#1 #2}_{#3 #4 #5 #6}}

\newcommand{\sixj}[6]{ \begin{Bmatrix}
  #1 & #2 & #3 \\
  #4 & #5 & #6 
\end{Bmatrix}}
\newcommand{\ninej}[9]{ \begin{Bmatrix}
  #1 & #2 & #3 \\
  #4 & #5 & #6 \\
  #7 & #8 & #9
\end{Bmatrix}}

\newcommand{\qnpr}[1]
{
  #1^{\phantom{\prime}}
}

\usepackage{graphicx}
\usepackage{cases}
\usepackage{multirow}
\usepackage{xcolor}
\usepackage{ulem}
\usepackage{multirow}
\usepackage{hyperref}
\definecolor{BlueDijon}{RGB}{31,119,180}

\begin{document}

\title{Modeling Halo-states and broad Feshbach resonances in ultracold dysprosium gases}

\author{Charbel Karam}
\affiliation{Universit\'e Bourgogne Europe, CNRS, Laboratoire Interdisciplinaire Carnot de Bourgogne ICB UMR 6303, 21000 Dijon, France}
\author{Olivier Dulieu}
\affiliation{Universit\'e Paris-Saclay, CNRS, Laboratoire Aim\'e Cotton, 91400 Orsay, France}
\author{Maxence Lepers}
\affiliation{Universit\'e Bourgogne Europe, CNRS, Laboratoire Interdisciplinaire Carnot de Bourgogne ICB UMR 6303, 21000 Dijon, France}

\begin{abstract}
In this work, we model the spectrum of the weakly bound $^{162}$Dy$_2$ molecules in the presence of an external magnetic field. Their energies and multi-channel eigenfunctions are calculated using the Mapped Fourier Grid Hamiltonian method, well-suited for rovibrational levels of very large amplitude. The long-range Dy-Dy interactions are modeled using updated values of the anisotropic $C_6$ coefficients. Based on known bonding properties of lanthanide atoms, we assume an isotropic short-range potential, determined by a single coefficient $C_{12}$ that is calibrated with experimental measurements presented in a joint publication. We demonstrate that, with a small number of partial waves, we are able to reach convergence for two so-called {}``halo'' states, whose energies weakly depend on magnetic field. Our work is an important step in the deep understanding of broad Feshbach resonances in ultracold lanthanide gases.
\end{abstract}

\maketitle

\section{Introduction}

The field of ultracold quantum gases has undergone remarkable development over the past decades, driven by advances in laser cooling, trapping techniques, and the control of atomic interactions using external fields. Among these systems, gases with long-range dipolar interactions have emerged as a central platform for exploring novel regimes of quantum many-body physics. In contrast to systems dominated by short-range contact interactions, long-range and anisotropic interactions enable access to a rich variety of collective behaviors and exotic phases of matter \cite{softley_cold_2023, cornish_quantum_2024,karman_ultracold_2024,langen_quantum_2024}.

Magnetic lanthanide atoms, such as erbium and dysprosium constitute a particularly promising class of dipolar quantum gases \cite{norcia_developments_2021, chomaz_dipolar_2022}. These species possess a large magnetic moment, which gives rise not only to magnetic dipole-dipole interactions but also to sizable anisotropic van der Waals interactions.

The realization of Bose-Einstein condensation with lanthanide atoms has enabled the observation of a number of striking phenomena, including quantum droplets \cite{petrov_quantum_2015, cabrera_quantum_2018}, roton excitations \cite{petter_probing_2019}, and self-organized phases. These systems thus provide a robust and coherent platform for the study of dipolar many-body physics and quantum simulation. Despite these spectacular advances, several key challenges remain, particularly concerning the control and understanding of collisional properties in the presence of strong anisotropy.

The complex electronic structure of lanthanide atoms, and in particular their large angular momentum, results in a very dense spectrum of weakly-bound molecular levels and Feshbach resonances \cite{frisch_quantum_2014, maier_emergence_2015, maier_broad_2015, frisch_ultracold_2015, lucioni_dysprosium_2018, khlebnikov_characterizing_2021}. Modeling them with coupled-channel scattering calculations, and reaching the same precision as in pairs of alkali-metal atoms, is beyond current computational possibilities. It led researchers to resort to statistical methods applied in the field of quantum chaos. Technically speaking, the sought after anisotropic long-range interactions between atoms have the drawback of coupling a large number of collision partial waves, making numerical convergence hard to reach.

Moreover, the codes that model atom-pair collisions or weakly-bound levels must be fed with information about the interatomic interactions. In the ultracold regime, the latter are usually separated into the long-range region, crucial in ultracold collisions and whose modeling is rather well-established, and the short-range one, which in simpler systems, is commonly treated using potential-energy curves calculated with quantum-chemistry methods. However, even in alkali-atom pairs, the limited precision of such calculations requires to adjust the curves to reproduce, for example the s-wave scattering length. To describe Feshbach resonances between alkali-metal atoms, two potential-energy curves are adjusted. However, in lanthanide pairs, the number of curves dissociating in two ground-level atoms is way much larger: 91 for Er$_2$ and 153 for Dy$_2$. Based on the computed \textit{ab initio} curves, a decomposition on irreducible tensor operators can performed, allowing for reducing the number of independent quantities \cite{tiesinga_relativistic_2021}. 

An alternative approach, that we adopt in this article, consists in assuming a simple and common form for all short-range potential-energy curves, through a repulsive term of Lennard-Jones type, smoothly connected to the long-range potential-energy curves. How simplistic this choice may appear, it is nevertheless physically-grounded. It relies on the known binding properties of lanthanide atoms and ions, in particular from quantum-chemical studies \cite{gonzalez-martinez_feshbach_2015, tiesinga_relativistic_2021, li_zero-field_2026}. The computed curves all possess a rather shallow (around or below 1000~\cmi{}) potential well, typical of molecules composed of closed-shell atoms. This suggests that the weak bond is formed by the $6s^2$ subshell, while the open and submerged $4f$ subshell is to a large extent spectator. By contrast, its magnetic moment is responsible for small energy splittings between the curves that are parallel to each other \cite{gonzalez-martinez_feshbach_2015, tiesinga_relativistic_2021}.

In this work, we study the weakly-bound levels of the Dy$_2$ molecules just below its lowest dissociation limit. To that end, we carefully model the long-range interactions, with special attention on the anisotropic Van der Waals term, for which we give revised values of the $C_6$ coefficients. We assume a single and isotropic repulsive term $C_{12} / R^{12}$; but here, the coefficient $C_{12}$ is calibrated using experimental bound-state energies at a given magnetic field \cite{exp-C6}. We then model two special rovibrational levels with an energy weakly depending on the magnetic field, as in Ref.~\cite{maier_broad_2015}, but including more partial waves. This allows us for already observing an overall good convergence of the energy with partial waves up to $\ell = 4$.

We calculate the bound-level energies using the Mapped Fourier Grid Hamiltonian (MFGH) method, which is well suited for rovibrational levels whose wave functions are mostly located in the long-range region. This method was already employed in Refs.~\cite{maier_emergence_2015, makrides_fractal_2018} at zero magnetic field, and the obtained eigenfunctions are then used as basis states for calculations at non-zero field. Here, MFGH calculations are carried out at each magnetic field, which presents two advantages. Firstly, calculations can be performed at any desired field amplitude, without any limitation on the range of validity. Secondly, our computed energies are not functions of zero-field descretized-continuum states. This is interesting because we investigate levels a few MHz below the dissociation limit, whereas the previous studies dealt with statistical properties of more deeply bound levels.

The paper is organized as follows. In Sec.~II, we introduce the full interaction Hamiltonian and the basis set, including the Zeeman interaction and long-range coupling terms, and we discuss the choice of a Lennard-Jones-type short-range potential. In Sec.~III, we present the mapped Fourier grid method used to compute the bound states. Section~IV details the calibration procedure used to determine the short-range coefficient. In Sec.~V, we present the resulting Zeeman diagrams. Section~VI discusses the role of anisotropic van der Waals interactions, and Sec.~VII presents a convergence analysis with respect to the partial-wave basis.

\section{Hamiltonian and basis representations}

The full Hamiltonian of two interacting atoms in the presence of an external magnetic field is written as
\begin{equation} \label{Hamilotnian}
  H = T_R + \frac{\hbar^2\hat{\ell}^2}{mR^2} + V_{\mathrm{SR}}(R) 
     + V_{\mathrm{LR}}(R)
     + \sum_{i=1}^2 \biggl( H_0(i) + H_\mathrm{Z}(i)\biggr) , 
\end{equation}
where the first two terms denote the radial and angular parts of the relative kinetic energy, depending on the reduced Planck constant $\hbar$, the mass $m$ of a single atom and on the interatomic distance $R$. The next two terms describe the interatomic interactions, split into the short range potential $V_{\mathrm{SR}}(R)$ and the long-range potential $V_{\mathrm{LR}}(R)$, including the magnetic dipole-dipole interaction (mDDI), as well as the isotropic and anisotropic Van der Waals (VdW) interactions. Finally, in the last two terms, $i=1,2$ labels the first and the second atom, $H_0(i)$ their internal Hamiltonian (set to zero since both are in their ground level), and $H_\mathrm{Z}(i)$ the Zeeman Hamiltonian describing the interaction of each atom with the magnetic field.

\subsection{Symmetrized and coupled bases}

In this study we consider two dysprosium atoms prepared in their electronic ground level $^5\text{I}_8$, characterized by electronic spin $S=2$ and orbital angular momentum $L=6$, yielding total atomic angular momenta $j_1 = j_2 = 8$. We focus on the bosonic isotope ${}^{162}$Dy which has a zero nuclear spin $I=0$.

The Hamiltonian of Eq.~\eqref{Hamilotnian} is expressed in the space-fixed, symmetrized basis of fully coupled angular momenta, expressed as a function of the unsymmetrized one in the general form
\begin{equation}\label{eq_fully_coupled_basis}
   \begin{split}
        |[j_1, j_2] j_{12} \ell J M; {\eta} \rangle= &\frac{1}{\sqrt{2(1+\delta_{j_1,j_2})}}\\
        \times \bigg( | j_1, j_2, j_{12} \ell J M\rangle +& \eta \varepsilon |j_2,j_1, j_{12} \ell J M\rangle \bigg)
    \end{split}
\end{equation}
where $\varepsilon = (-1)^{j_1+j_2- j_{12}+\ell}$, and $\eta = + 1$ for identical bosons. In the basis \eqref{eq_fully_coupled_basis}, the total angular momentum of each atom $j_1$ and $j_2$ are coupled to give $j_{12}$. The latter, coupled to the partial wave $\ell$, yields the total angular momentum $J$ of the Dy$_2$ complex and its projection $M$ along the quantization axis in the direction of the magnetic field.
Since $j_1=j_2$, the condition $\varepsilon\eta = 1$ must be satisfied, in order to avoid null vectors, which implies even $j_{12} + \ell$. Under that condition, symmetrized and unsymmetrized basis states are identical, and so the braces $[\,]$ and the quantum number $\eta=1$ can be dropped in what follows.

The fully-coupled basis states of Eq.~\eqref{eq_fully_coupled_basis} are linked to the fully uncoupled ones through
\begin{equation}\label{coupled_to_uncoupled}
 \begin{split}
&  | j_1 j_2, j_{12} \ell, J M\rangle 
    \\
   = &\sum_{m_{12}, m_{\ell}} C^{JM}_{j_{12} m_{12} \ell m_\ell} 
    \: | j_1 j_2, j_{12} m_{12},
   \ell m_\ell \rangle \\
   =& \sum_{\substack{{m_1},{m_2}\\
           {m_{12}, m_{\ell}}}} C^{JM}_{j_{12} m_{12} \ell m_{\ell}} 
     C^{j_{12} m_{12}}_{{j_1 m_1} {j_2 m_2}} | j_1 m_1, j_2 m_2, 
    \ell m_{\ell} \rangle ,
 \end{split}
\end{equation}
where $m_1, m_2, m_{\ell} $ and $ m_{12}$ are respectively the projections of $j_1, j_2, \ell$ and $j_{12}$ on the quantization axis along the $\mathbf{B}=B \mathbf{u}_z$ field, and $C_{a\alpha b\beta}^{c\gamma}$ are Clebsh-Gordan (CG) coefficients \cite{varshalovich1988}. The three bases introduced from the top to the bottom of Eq.~\eqref{coupled_to_uncoupled} are called \textit{fully-coupled}, \textit{partially-coupled} and \textit{uncoupled} basis of angular momenta.

We consider two atoms prepared in the lowest Zeeman sublevel $m_1 = m_2 = -8$, and colliding in the s-wave regime $\ell = m_\ell = 0$. The last CG coefficient of Eq.~\eqref{coupled_to_uncoupled} implies $m_{12} = m_1 + m_2 = -16$, and so $j_{12} = 16$. In the fully-coupled basis, this corresponds to the state $| j_1=j_2=8, j_{12}=16, \ell=0, J=16, M=-16 \rangle$. Under the action of Hamiltonian \eqref{Hamilotnian}, this state is coupled to states with different values of $j_{12}$, $\ell$ and $J$s, but with the same $M$. We consider even partial waves up to $\ell_{\mathrm{max}} = 8$, probing that convergence is reached for $\ell_{\mathrm{max}} = 4$. This truncation is well justified for describing $s$-wave–dominated Feshbach resonances.
Even $\ell$-values also impose even $j_{12}$-values, while $J$ can be even and odd.

Given these angular momentum constraints, we construct a coupled-channel basis with total angular momentum up to $J_{\mathrm{max}} = j_1 + j_2 + \ell_\mathrm{max} = 20$, while fixing the total projection to $M = -16$. This results in a basis set comprising 14 states. For subspaces containing partial waves up to $\ell_\mathrm{max}=6$ ($\ell_\mathrm{max}=8$), the basis set consists of $30$ ($55$) vectors.

\subsection{Zeeman interaction}

Dysprosium atoms possess a magnetic dipole moment $\mu_z$ such that
\begin{align}\label{magnetic_moment}
  \langle j_i m'_i| \mu_{z} | j_i m_i \rangle & 
   = \frac{C^{j_im'_i}_{ j_i m_i 1 0}} {\sqrt{2j_i+1}}
   \langle j_i \| \mathbf{\upmu} \| j_i \rangle \nonumber \\
  & = - \mu_B g_i \frac{C^{j_im'_i}_{ j_i m_i 1 0}}{\sqrt{2j_i+1}}
   \langle  j_i  \| \mathbf{J}_i \| j_i \rangle
  \nonumber \\
  & = - \mu_B g_i {C^{j_im'_i}_{ j_i m_i 1 0}} \sqrt{j_i(j_i+1)}
  \nonumber \\
  & = - \mu_B g_i m_i \delta_{m_im'_i} \,,
\end{align}
with $\delta$ the Kronecker symbol, $\mu_B$ the Bohr magneton and $g_i$ the Landé factor of atom $i$. For a Dy atom in the ground state ($^5I_8$) $g_i=1.24159$ giving a magnetic dipole moment of $ 9.93272 \, \mu_B$ \cite{NIST-ASD}.

When a magnetic field $\mathbf{B}=B \mathbf{u}_z$ is applied, the interaction between the atoms and the field is described by the Zeeman Hamiltonian $\sum^2_{i=1}H_\mathrm{Z}(i) = -(\mathbf{\upmu}(1)+\mathbf{\upmu}(2))\cdot\mathbf{B}=-(\mu_{z}(1)+\mu_{z}(2))B$.
Using equations~\eqref{coupled_to_uncoupled} and~\eqref{magnetic_moment} and \cite{varshalovich1988,li_purely_2019}, we can write the Zeeman matrix element in the coupled basis \eqref{eq_fully_coupled_basis} as

\begin{widetext}
\begin{equation}
 \begin{split}
    \bra{j_1 j_2,j'_{12} \ell',J' M'} -(\mu_{z}(1)+\mu_{z}(2))&B\ket{j_1 j_2,j_{12} \ell,J M} =\\
    -\delta_{\ell\ell'} \,\mu_B B \sqrt{(2J+1)(2j_{12}+1)(2j'_{12}+1)} \sixj{j_{12}}{\ell}{J}{J'}{1}{j'_{12}} &\CG{J'}{M'}{J}{M}{1}{0} \times \\
    \bigg[ (-1)^{j_1+j_2+j_{12}+j'_{12}+\ell+J} g_1  \sixj{j_1}{j_2}{j_{12}}{j'_{12}}{1}{j_1} \sqrt{j_1(j_1+1)(2j_1+1)}
   &+(-1)^{j_1+j_2+\ell+J} g_2  \sixj{j_2}{j_1}{j_{12}}{j'_{12}}{1}{j_2} \sqrt{j_2(j_2+1)(2j_2+1)}\bigg] , \\
 \end{split}
\end{equation}
where the quantities between curly brackets are Wigner 6-j symbols. The triangular inequalities on $\CG{J}{M}{J'}{M'}{1}{0}$ show that $\Delta M=M'-M=0$ and that $\Delta J= J'-J= 0,\pm1$, and the 6-j symbols of the third line impose $\Delta j_{12} = j'_{12}-j_{12} = 0,\pm1$.

\subsection{Long-range interaction potentials}\label{Sec:long_range}

\subsubsection{Matrix elements}

At long distances, the two atoms interact through the magnetic dipole-dipole, and the electric Van der Waals terms,  the latter being both isotropic and inosotropic. The corresponding potential can be written in three terms as
\begin{equation}
  V_{\mathrm{LR}}(R) = V_\mathrm{mDDI}(R) + V_\mathrm{VdW}^\mathrm{iso}(R) + V_\mathrm{VdW}^\mathrm{aniso}(R)
\end{equation}
where the mDDI matrix elements in the basis \eqref{eq_fully_coupled_basis} are given by
\begin{equation}
\begin{split}
 \bra{j_1 j_2 j'_{12} \ell' J' M'} V_\mathrm{mDDI}(R)
  \ket{j_1 j_2 j_{12} \ell J M} 
  = & - \frac{\mu_0}{4 \pi} \frac{\sqrt{30}}{R^3} 
  (-1)^{j_{12}+L'+J} C^{\ell'0}_{\ell020} 
  \sqrt{(2\ell+1)(2j_{12}+1)(2j'_{12}+1)} \\
 \times & \ninej{j_1}{j_2}{j'_{12}}{j_1}{j_2}{j_{12}}{1}{1}{2}
  \sixj{j_{12}}{\ell}{J}{\ell'} {j'_{12}}{2} 
  \bra{j_1}| \mathbf{\upmu} |\ket{j_1} \bra{j_2}| \mathbf{\upmu} |\ket{j_2}
  \times \: \delta_{JJ'}\delta_{MM'} \: 
\end{split}
\end{equation}
%
where $\mu_0$ is the vacuum permeability, $\{ \vdots \vdots \vdots \}$ a Wigner 9-j symbol, and $\bra{j_i}| \mu_1(i) |\ket{j_i}$ the reduced matrix element of the magnetic moment of atom $i$ given in equation~\eqref{magnetic_moment}. In this case, $\Delta L = L'-L = 0, \pm1, \pm2$ and $\Delta j_{12} = 0, \pm1, \pm2$.

The VdW term is the second-order correction to the electric dipole-dipole interaction. We take it from Eq.~(A.14) of Ref.~\cite{lepers_hdr_2025}, setting $\ell_A = \ell_B = \ell'_A = \ell'_B = 1$.
\begin{align}
  \left\langle \qnpr{j_1} \qnpr{j_2} j'_{12} \ell' J' M' 
  \right| \mathrm{V}_\mathrm{VdW}(R) \left|
  \qnpr{j_1} \qnpr{j_2} \qnpr{j_{12}} \ell J M \right\rangle
  = & -\frac{15 \, \delta_{JJ'}\delta_{MM'} \, (-1)^{j_{12}+\ell'+J}}
            {8\pi^2\epsilon_0^2 \, R^6}
    \sum_{k_{1}k_{2}k}
    \left(-1\right)^{k_{1}+k_{2}} \left[k_1 k_2\right] 
    \left[k j_{12} j'_{12} \ell \right]^{1/2}
  \nonumber \\
  \times & \, C_{2,0,2,0}^{k0} C_{\ell0k0}^{\ell'0} 
    \ninej{1} {1} {k_1}
          {1} {1} {k_2}
          {2} {2} {k}
    \ninej{k_1} {k_2} {k      }
          {j_1} {j_2} {j'_{12}}
          {j_1} {j_2} {j_{12} }
    \sixj{j_{12}}{\ell}{J}{\ell'}{j'_{12}}{k}
    \sum_{j''_{1} j''_{2}} (-1)^{j_1+j''_1+j_2+j''_2}
  \nonumber \\
  \times &
    \sixj{1}{1}{k_1} {j_1}{j_1}{j''_1}
    \sixj{1}{1}{k_2} {j_2}{j_2}{j''_2}
    \frac{ \left| \left\langle j''_{1} \right\| \mathbf{d}
      \left\| j_{1} \right\rangle
      \left\langle j''_{2} \right\| \mathbf{d}
      \left\| j_{2} \right\rangle \right|^2 }
    { E_{j''_1} + E_{j''_2} - E_{j_1} - E_{j_2} } \,,
  \label{eq:vdw}
\end{align}
\end{widetext}
where $[ab \cdots c] = (2a+1) \times (2b+1) \times \cdots \times (2c+1)$, and $|j''_i\rangle$ represents the excited levels of atom $i$ that are coupled to the ground level by the electric-dipole operator $\mathbf{d}$. Here, their energy is $E_{j''_i}$ while $E_{j_1} = E_{j_2} = 0$.

Equation \eqref{eq:vdw} contains sums on the coupled-tensor ranks $k_1$, $k_2$ and $K$ such that $0\le k_{1,2} \le 2$ and $|k_1-k_2| \le k \le k_1+k_2$ with $k_1+k_2$ and $k$ even. Since the term corresponding to $k_1 = k_2 = k = 0$ is diagonal, it is written as $\langle V_\mathrm{VdW}(R) \rangle = -C_{6,00} / R^6$, where $C_{6,00}$ is called the isotropic $C_6$ coefficient. By contrast, for $k_i \neq 0$, Eq.~\eqref{eq:vdw} accepts non-diagonal terms that are referred to as anisotropic. They are factorized into one term containing the sum on atomic excited levels and a term comprising angular-algebra quantities like Wigner symbols. Here, we take the same definition as in Ref.~\cite{li_optical_2017}
\begin{align}
  C_{6,k_1 k_2} = & \, \frac{2}{[j_1 j_2]^{1/2}}
    \sum_{j''_1 j''_2} \left(-1\right)^{j_1+j''_1+j_2+j''_2}
    \sixj{1}{1}{k_1}{j_1}{j_1}{j''_1}
  \nonumber \\
    & \times \sixj{1}{1}{k_2}{j_2}{j_2}{j''_2}
    \frac{\left|\left\langle j''_1 \right\| 
      \mathbf{d} \left\| j_1 \right\rangle
      \left\langle j''_2 \right\| \mathbf{d} 
      \left\| j_2 \right\rangle \right|^{2}}
    { E_{j''_1} - E_{j_1} + E_{j''_2} - E_{j_2}} \,
  \label{eq:c6coeff}
\end{align}
where we set $4\pi\epsilon_0 = 1$ to have $C_{6,k_1 k_2}$ in atomic units.

The various literature studies came to a similar conclusion \cite{petrov_anisotropy-induced_2012, maier_emergence_2015, li_optical_2017}: among anisotropic terms, those corresponding to $(k_1,k_2) = (0,2)$ and $(2,0)$ dominate over those corresponding to $(1,1)$ and $(2,2)$. But as pointed out in the Appendix of Ref.~\cite{mccann_magnetic_2021}, there is a strong dispersion among $C_{6,20}$ coefficients. That is why, here, we present new results based on more accurate atomic-structure calculations.

\subsubsection{Calculations of $C_6$ coefficients}

In order to calculate the coefficients $C_6$ of Eq.~\eqref{eq:c6coeff}, we need a set of transition energies and transition dipole moments, between the Dy ground level $^5\text{I}_8$ of even parity, and odd-parity excited levels of angular momenta $j_i''=7$, 8, and 9. We calculate those quantities using the semi-empirical procedure described in Refs.~\cite{lepers_proposal_2016, lepers_fitaik_2023} and applied for the first time on Dy in Ref.~\cite{li_anisotropic_2017}. In that article, odd-parity levels were expanded on the two electronic configurations [Xe]$4f^9 5d 6s^2$ and [Xe]$4f^{10} 6s6p$, where [Xe] denotes the ground configuration of xenon. The computed atomic data were used to obtain the polarizabilities and $C_6$ coefficients. Our calculated polarizabilities were found in good agreement with experiments \cite{chalopin_anisotropic_2018, ravensbergen_accurate_2018}. Later, experimental energies, whenever known, were incorporated in the sum formulas of polarizabilities \cite{bloch_anisotropic_2024, journeaux_determination_2026}. This corresponds to the method {}``2~conf" mentioned below.

In the present work, we improve the odd-level description by adding in their modeling the electronic configuration [Xe]$4f^9 5d^2 6s$, giving the method {}``3~conf''. The fit of energy levels is performed with Cowan's suite of codes \cite{kramida_cowan_2019}, including 148 experimental levels of the NIST database \cite{NIST-ASD}; its standard deviation is equal to 49~\cmi{}. The scaling factors on monoelectronic transition integrals $\langle n'\ell' |r| n\ell \rangle$ are the same as in our previous works: 0.794 for 6s-6p, 0.800 for 5d-6p and 0.923 for 5d-4f. For our polarizability calculations, we assume an uncertainty of 12.1~\% on squared transition dipole moments \cite{bloch_anisotropic_2024}.

There are no experimental values of $C_6$ coefficients to benchmark our calculations. However, our computed polarizabilities, using the same underlying atomic properties, can be compared to measurements, as shown in Table \ref{tab:pola-c6}. We report the literature values at zero frequency (infinite wavelength) and at the wavelength of 1064~nm, far from atomic transitions, hence for which the polarizabilities, such as the coefficients $C_6$, are not oversensitive to any particular transition. The agreement with our values are very satisfactory for both methods. We note that at both wavelengths, the experimental tensor value is between our two calculations. 

\begin{table}
  \caption{Polarizabilities and $C_6$ coefficients (all in atomic units) computed with our two methods {}``2~conf'' and {}``3~conf'' (see text). Polarizabilities are compared with experimental results. Note that Ref.~\cite{schwerdtfeger_table_2019} is a critical compilation of various (experimental and theoretical) results. The notation $a(n)$ means $a \times 10^n$.}
  \centering
  \begin{tabular}{cccc}
  \hline \hline
    \multirow{2}{*}{Quantity} & \multicolumn{2}{c}{Method} &
    \multirow{2}{*}{Exp.} \\
  \cline{2-3}
    & 2 conf & 3 conf & \\
  \hline
    $\alpha_\mathrm{scal} (\lambda \to +\infty)$ 
     & $163.6 \pm 20.3$ & $162.4 \pm 20.1$ & $163 \pm 15^\text{a}$ \\
    $\alpha_\mathrm{scal} (\lambda = 1064\,\text{nm})$ 
     & $192.9 \pm 23.9$ & $191.4 \pm 23.7$ & $184.4 \pm 2.4^\text{c}$ \\
    $\alpha_\mathrm{tens} (\lambda \to +\infty)$ 
     & $1.1 \pm 22.6$ & $1.5 \pm 22.4$ & $1.4 \pm 0.1^\text{b}$ \\
    $\alpha_\mathrm{tens} (\lambda = 1064\,\text{nm})$
     & $1.5 \pm 26.6$ & $2.1 \pm 26.4$ & $1.7 \pm 0.6^\text{c}$ \\
  \hline
    $C_{6,00}$   & 2274 & 2250 \\
    $C_{6,20}$   & -3.267 & -5.205 \\
    $C_{6,11}$   & $8.244 (-2)$ & $7.411 (-2)$ \\
    $C_{6,22}$   & $7.682 (-3)$ & $1.587 (-2)$ \\
    $\Delta C_6$ & 14 & 22 \\
  \hline \hline
  \multicolumn{4}{l}{$^\text{a}$ Schwerdtfeger
    \textit{et al.}, Ref.~\cite{schwerdtfeger_table_2019}} \\
  \multicolumn{4}{l}{$^\text{b}$ Rinkleff \textit{et al.},
    Ref.~\cite{rinkleff_tensor_1994}} \\
  \multicolumn{4}{l}{$^\text{c}$ Ravensbergen \textit{et al.}, 
    Ref.~\cite{ravensbergen_accurate_2018}} \\  
  \end{tabular}
  %
  \label{tab:pola-c6}
\end{table}

In Table \ref{tab:pola-c6}, we also present our coefficients $C_{6,k_1k_2}$, as well as the spread $\Delta C_6$, which quantifies the anisotropy of the van der Waals interaction. The latter is defined as the difference between the largest and the smallest $C_6$ obtained after diagonalization of the operator $V_\mathrm{VdW}(R)$ in the body-fixed frame, see Eq.~(4.16) of Ref.~\cite{lepers_hdr_2025}. Following the trend on tensor polarizabilities, our $C_{6,20}$ and $\Delta C_6$ is roughly 50~\% larger in the {}``3~conf'' method, but still 8 times smaller than the value of Ref.~\cite{maier_emergence_2015} (188~a.u.) and in good agreement with the value of Ref.~\cite{petrov_anisotropy-induced_2012} (25~a.u.). Of course, we are aware that the large relative uncertainty estimated on the tensor polarizability can be transferred to the coefficient $C_{6,20}$ \footnote{which can be expressed using scalar and tensor polarizabilities at imaginary frequencies \cite{lepers_cold_nodate}}, since the modest value of both quantities comes from differences of large contributions that, by contrast, add up in the scalar and isotropic cases. This is illustrated on Table~\ref{tab:pola-c6-jpp}, where the different $(j''_1,j''_2)$ contributions are separated. Nevertheless, we highlight that (i) all our numerical calculations give small tensor polarizabilities as in experiments, and (ii) a small tensor polarizability is also expected in the framework of our effective model published in Ref.~\cite{li_anisotropic_2017}. Note that our isotropic coefficients $C_{6,00}$ are larger than those of literature (1873~a.u.~\cite{petrov_anisotropy-induced_2012} and 2003~a.u.~\cite{maier_emergence_2015}). In the rest of this article, we take the coefficients $C_6$ obtained with method {}``3 conf''.

\begin{table}
  \caption{Partial polarizabilities and $C_6$ coefficients (all in atomic units) computed with the method {}``3~conf'' (see text). The coefficients of Eq.~\eqref{eq:c6coeff} are expanded as $C_{6,k_1 k_2} = \sum_{j''_1 j''_2} C_{6,k_1 k_2}^{j''_1 j''_2}$ for $(k_1,k_2) = (0,0)$ and $(0,2)$. Note that $C_{6,20}^{j''_1 j''_2} = C_{6,02}^{j''_2 j''_1}$. Similar expansions are made on the static scalar and tensor polarizabilities.}
  \centering
  \begin{ruledtabular}
  \begin{tabular}{cccc}
   $j''_2$ & 7 & 8 & 9 \\
  \hline
    $\alpha_{\mathrm{scal}}^{j_{2}^{\prime\prime^{\phantom{I}}}}
      \, (\lambda \to +\infty)$ 
     & 48.0 & 55.0 & 60.5 \\
    $C_{6,00}^{j''_1=7,j_{2}^{\prime\prime^{\phantom{I}}}}$
     & 199.9 & 226.0 & 248.2 \\
    $C_{6,00}^{j''_1=8,j_{2}^{\prime\prime^{\phantom{I}}}}$
     & 226.0 & 255.5 & 280.7 \\
    $C_{6,00}^{j''_1=9,j_{2}^{\prime\prime^{\phantom{I}}}}$
     & 248.2 & 280.7 & 308.3 \\
  \hline
    $\alpha_{\mathrm{tens}}^{j_{2}^{\prime\prime^{\phantom{I}}}}
      \, (\lambda \to +\infty)$ 
     & -48.0 & 91.6 & -42.5 \\
    $C_{6,02}^{j''_1=7,j_{2}^{\prime\prime^{\phantom{I}}}}$
     &  75.5 & -142.2 &  65.8 \\
    $C_{6,02}^{j''_1=8,j_{2}^{\prime\prime^{\phantom{I}}}}$
     &  85.3 & -160.8 &  74.4 \\
    $C_{6,02}^{j''_1=9,j_{2}^{\prime\prime^{\phantom{I}}}}$
     &  93.7 & -176.6 &  81.7 \\
  \end{tabular}
  \end{ruledtabular}
  \label{tab:pola-c6-jpp}
\end{table}

\subsection{Short-range interaction model}

In molecules such as Dy$_2$, Er$_2$, Tm$_2$ \cite{tiesinga_relativistic_2021, li_zero-field_2026} as well as Yb$_2$ \cite{wang1998, visentin_2021}, the chemical bonding is mainly associated with the closed outermost $6s^2$ electronic shell of the atoms. The $4f$ electrons, although responsible for the strong magnetic properties of these species, contribute only weakly to the chemical bond. As a consequence, the interaction potentials are expected to be relatively shallow, comparable to those of alkaline-earth dimers, with typical well depths on the order of $700$--$1000\,\mathrm{cm}^{-1}$. 

Furthermore, the \textit{ab initio} calculations made on Er$_2$, Tm$_2$ \cite{tiesinga_relativistic_2021}, Dy$_2$ \cite{li_zero-field_2026}, but also LiEr \cite{gonzalez-martinez_feshbach_2015}, show the potential-energy curves correlated to the lowest dissociation limit are closely stacked on top of each other. This suggest that this inner part of the potentials are roughly independent of the angular momentum projections, and thus that it is associated with an isotropic interaction.

Therefore, in order to describe the short-range potential modeling the repulsive part of the interaction, we assume a diagonal term, roughly reproducing the calculated potential depth and number of vibrational levels. Among possible functional forms, we take the simplest one, namely the repulsive branch of the Lennard-Jones potential
\begin{equation}
 \langle V_{\mathrm{SR}}(R) \rangle = \frac{C_{12}}{R^{12}},
\end{equation}
The parameter $C_{12}$ is taken as adjustable, and its choice is discussed in detail in Sec.~\ref{Section_Calibration}.

\section{Bound-state calculations}\label{Sec:bound_state calculations}

Once the full set of interaction potentials is computed, the bound states are obtained by diagonalizing the coupled-channel Hamiltonian using the Mapped Fourier Grid Hamiltonian (MFGH) method \cite{kokoouline1999, kokoouline2000, willner2004}.

Unlike previous approaches used for multichannel bound-state calculations in highly magnetic lanthanides \cite{maier_emergence_2015, makrides_fractal_2018}, our method directly diagonalizes the complete coupled-channel Hamiltonian for each magnetic field value. By contrast, in Refs.~\cite{maier_emergence_2015, makrides_fractal_2018}, the calculations were performed by first obtaining the eigenstates at $B=0$ using a Fourier grid method, where the total angular momentum $J$ remains a good quantum number, and subsequently using these states as a basis to describe the system at finite magnetic fields. The method employed in Ref.~\cite{mccann_magnetic_2021} separates the Hamiltonian into diagonal and off-diagonal contributions, where the diagonal terms define diabatic potentials whose eigenstates are obtained using a Fourier grid approach, and subsequently serve as a basis to reconstruct the final spectrum. In both methods, the calculations of radial wave functions is only performed once, at $B=0$. But obtaining well converged bound-state energies at finite fields requires $B=0$ discretized continuum wave functions that are sensitive to the radial grid extension. Because in our study, we focus on energies extremely close (a few MHz) to the dissociation limit in comparison to Refs.~\cite{maier_emergence_2015, makrides_fractal_2018, mccann_magnetic_2021}, we get around that potential obstacle, by calculating bound-state energies at each magnetic field. Though computationally more costly, this method also has the advantage of being applicable at any magnetic field amplitude.

In the MFGH method, the radial coordinate is discretized over a finite interval $[R_\mathrm{min};R_\mathrm{max}]$ using $N_{\text{point}}$ grid points. In order to efficiently describe weakly bound states close to the dissociation limit, whose wavefunctions extend over large distances, a non-uniform grid is employed. Within the MFGH approach, the grid is generated through a mapping procedure in which the local spacing is adapted to the interaction potential. The mapping is determined from an energy parameter $V_{\mathrm{max}}$, which sets the maximum momentum accessible to the system and therefore the spatial resolution required to represent the wavefunction. The local grid step is then given by \cite{kokoouline1999,kokoouline2000,willner2004, osseni2009, vexiau_phd_2012}
\begin{equation}
  \label{s(R)}
  s(R) = \frac{\pi \hbar} {\sqrt{2\mu\left(V_{\mathrm{max}}-V(R)\right)}},
\end{equation}
where $\mu$ is the reduced mass and $V(R)$ is the interaction potential at internuclear distance $R$. This procedure naturally concentrates grid points in regions with rapidly oscillating wave functions, while it uses a larger step size in the asymptotic region, thereby reducing the overall computational cost without compromising numerical accuracy. To further refine the mapping, we introduce a numerical scaling parameter $\beta_{\mathrm{map}}$, defined as the ratio between the actual grid step and the value given by equation~(\ref{s(R)}). Choosing $\beta_{\mathrm{map}}<1$ decreases the grid spacing relative to the mapped value and improves the representation of the classically-forbidden region in which the wave function decays exponentially. In the present calculations, we use $R_\mathrm{min}=5.5~a_0,R_\mathrm{max}=1000~a_0$ and $\beta_{\mathrm{map}}=0.1$, $a_0$ being Bohr's magneton.

\begin{figure}[h!]
    \centering
    \includegraphics[width=1\linewidth]{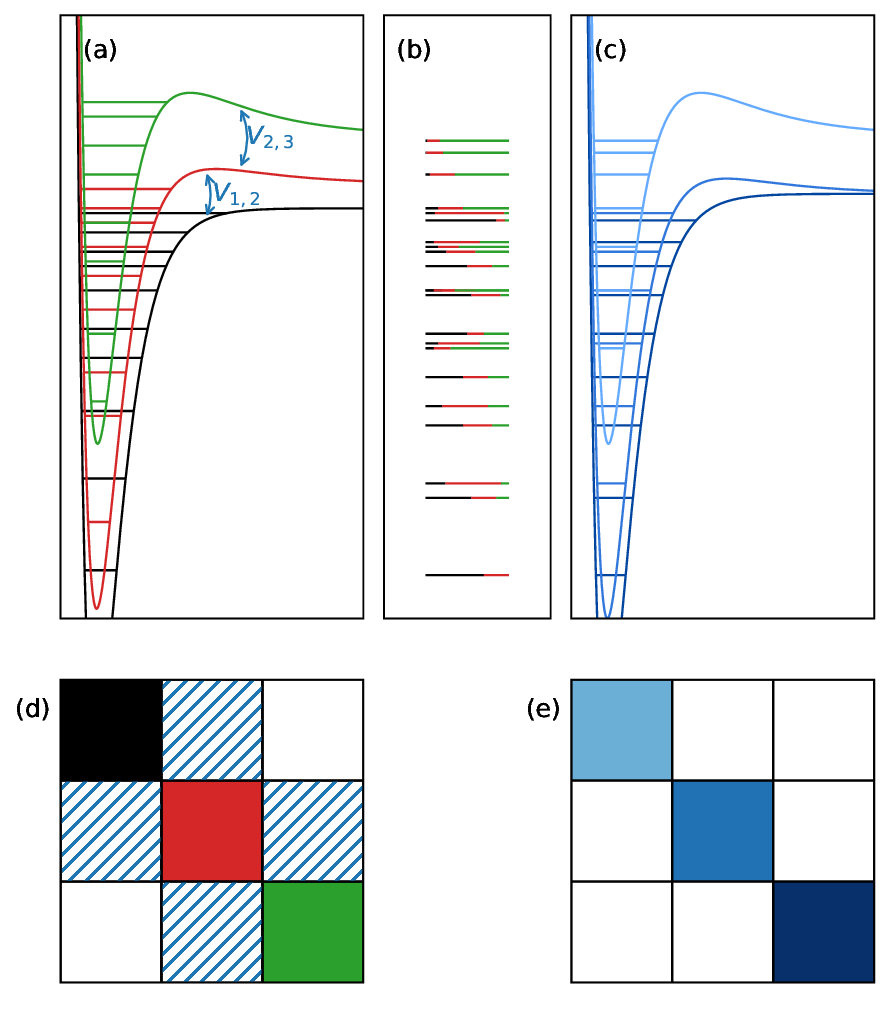}
\caption{Illustrative example of a three-channel model. (a) Three representative diabatic potential-energy curves, each supporting a set of bound states. Couplings between channels are indicated by the blue curved arrows; in the example shown, the nonzero couplings are $V_{1,2}$ and $V_{2,3}$. (b) Bound energy levels obtained after diagonalization of the coupled-channel Hamiltonian. The corresponding bound states are shown as tricolored horizontal segments, indicating that each state is a linear combination of the diabatic basis states. The relative color weights follow the same code as in panel (a) and represent the contribution of each diabatic channel to the three-channel eigenstate. (c) Adiabatic potential-energy curves with the corresponding bound levels obtained by solving the bound-state problem for each adiabatic potential independently. The blue color shading allows tracking which adiabatic {}``mono-potential'' bound states are associated with a given adiabatic potential. (d) Schematic representation of the Hamiltonian associated with panel (a), written in the diabatic basis. Diagonal colored blocks correspond to the diabatic channel energies and use the same color code as the potentials in panel (a). Coupling matrix elements are represented by blue hatching and appear in the off-diagonal blocks. (e) Schematic representation of the Hamiltonian in the adiabatic basis. In this representation, the Hamiltonian is diagonal and its diagonal elements correspond to the adiabatic energies shown in panel (c).}
    \label{fig:illustration:diab_adiab}
\end{figure}

For a system involving $N_{\text{chan}}$ coupled channels, the total Hamiltonian is represented as a matrix of dimension $N_{\text{chan}} N_{\text{point}} \times N_{\text{chan}} N_{\text{point}}$. 
The potential energy operator is diagonal with respect to the spatial grid and is therefore represented by block matrices whose diagonal elements correspond to the potential energy evaluated at each grid point for a given channel. The coupling between channels gives rise to off-diagonal blocks, which connect different channel components at the same grid points.
The radial kinetic energy operator $T_R$ is evaluated in the momentum representation, where it is diagonal. 
The full Hamiltonian \eqref{Hamilotnian} is then diagonalized to obtain $N_{\text{chan}} \times N_{\mathrm{point}}$ eigenvalues and eigenvectors, the lowest of which representing bound levels and the others representing states of the discretized continuum. Each resulting eigenvector corresponds to a linear combination of the bare basis states \eqref{eq_fully_coupled_basis}. 

Since most of this study focuses on very weakly-bound levels, the numerical diagonalization is performed within a restricted eigenvalue window, rather than computing the complete set of eigenstates. 

Figure~\ref{fig:illustration:diab_adiab} illustrates different approaches using a simplified three-channel model ($N_\mathrm{chan}=3$) with arbitrary parameters chosen solely for illustrative purposes. The upper part of the figure compares three types of bound-state calculations. Panel~(a) shows the diabatic potential-energy curves, for which bound-state calculations are performed independently while neglecting couplings between channels. The bound levels associated with each potential are indicated using the corresponding color code. 
To perform a full coupled-channel bound-state calculation, the couplings between the different diabatic channels must be included. These couplings are represented schematically by the curved arrows in panel~(a) and equivalently by the blue hatched off-diagonal matrix elements in panel~(d). The resulting coupled-channel energy spectrum is shown in panel~(b). Each eigenstate obtained from the coupled calculation is composed of an admixture of the diabatic basis states. The composition of each eigenstate depends on both its energy and the strength of the couplings, as illustrated by the tricolored horizontal segments. The relative color weights follow the same code as in panel~(a) and indicate the contribution of each diabatic channel to the corresponding adiabatic eigenstate.

A third approach consists of the adiabatic approximation, illustrated in panel~(c), where independent bound-state calculations are performed for each adiabatic potentials separately. The latter are obtained by diagonalizing Hamiltonian \eqref{Hamilotnian} at each $R$, but without the radial kinetic energy $T_R$. 
In the matrix representation shown in panel~(e), this corresponds to a block-diagonal Hamiltonian in which the couplings are implicitly incorporated into the adiabatic potential energies.
The validity of the adiabatic approximation depends on the relative amplitudes of the diabatic energies and couplings shown on panel~(a).

In the present work, we perform full coupled-channel calculations using the 14 potential curves of the employed basis set. While this approach provides the complete coupled energy spectrum, it does not directly identify how many bound states can be associated with a given potential, since each resulting eigenstate consists of an admixture of diabatic basis states. However, an estimate of the number of bound states associated with a given potential can be obtained within the adiabatic approximation, where each adiabatic potential supports its own independent set of bound levels. 

\section{Calibration of the $C_{12}$ coefficient} \label{Section_Calibration}

Lennard-Jones potentials have already been used to describe the Dy$_2$ molecule in literature.
In Ref.~\cite{augustovicova_manifestation_2018}, the $C_{12}$ coefficient was chosen to reproduce the depth of the potential well reported in \cite{petrov_anisotropy-induced_2012}, while in Ref.~\cite{mccann_magnetic_2021}, it was chosen to give a potential depth on the \cmi{}-range, that is much larger than the strength of long-range energies, but much smaller than the expected actual depth. Here, we consider a range of $C_{12}$ values corresponding to potential depths of approximately $700 - 1100$~\cmi{}, close to what is expected \cite{petrov_anisotropy-induced_2012}.

To identify an appropriate value, we perform a numerical calibration based on available spectroscopic data. In particular, the experimental measurements indicate the presence of a halo state whose energy varies slowly as a function of the magnetic field, and that dissociates at approximately $22~\mathrm{G}$ \cite{exp-C6}. In the present study, we use as a calibration point the measured bound-state energy at $B=8.795~\mathrm{G}$, corresponding to $E_\mathrm{exp}=-1.970~\mathrm{MHz}$ relative to the dissociation threshold $(m_1=-8,m_2=-8)$. Alternative couples $(B,E_\mathrm{exp})$ can be chosen, provided that they are not affected by avoided crossings with other energy branches \cite{exp-C6}.

\begin{figure} [h!]
    \centering
    \includegraphics[scale=0.43]{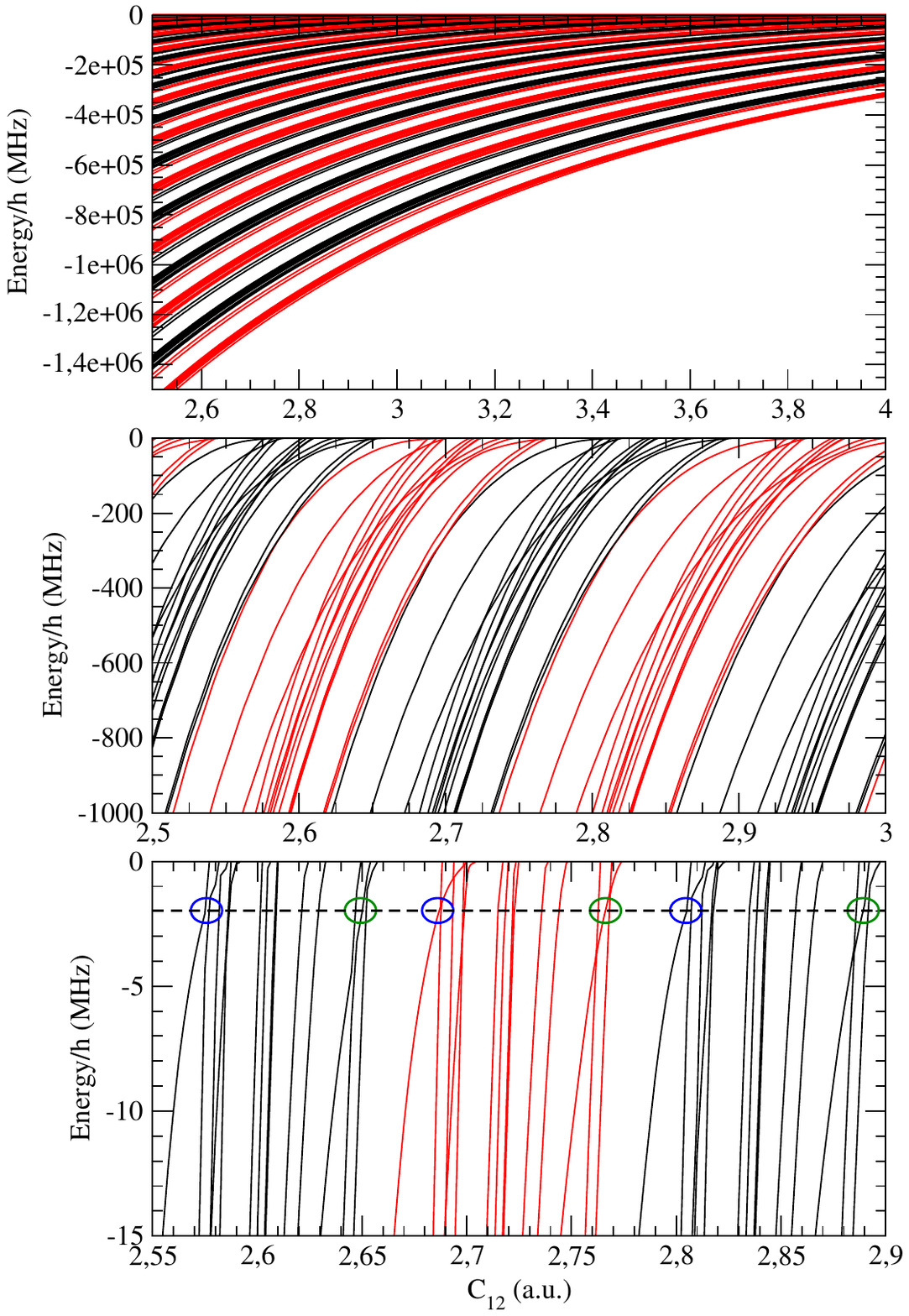}
    \caption{Selected bound-state energies as a function of the short-range parameter $C_{12}$. Upper panel: Global view of the selected spectrum. The color coding is used for visual guidance only: alternating black and red colors distinguish successive rovibrational manifolds, each comprising 14 bound levels. Middle panel: Enlarged view within $1\,\mathrm{GHz}$ of the dissociation threshold, highlighting the evolution of the levels as they approach dissociation over a reduced range of $C_{12}$. Lower panel: View within $5\,\mathrm{MHz}$ below the dissociation threshold, focusing on three selected rovibrational manifolds. The horizontal black dashed line indicates the experimentally measured energy of the last bound state at $B = 8.795\,\mathrm{G}$. The intersections between the slowly varying levels and this reference energy are marked by circles, yielding six crossing points in total. Within each manifold, two such points are identified and highlighted (blue and green), corresponding to the features tracked in the zoomed-in regions.}
    \label{fig:E_C12}
\end{figure}

The bound-state calculations are performed for the 14 coupled potential energy curves over a range of $C_{12}$ values at a fixed magnetic field $B = 8.795\,\mathrm{G}$, as shown in Fig.~\ref{fig:E_C12}. 
Since the Hamiltonian is diagonalized within a restricted range of eigenvalue indices, a fixed interval must be defined throughout the $C_{12}$ scan. This interval is determined from the smallest considered value of $C_{12}=2.5\times 10^{8}$~a.u., which gives 350 eigenvalues below the lowest dissociation limit. As $C_{12}$ increases, the interaction potentials become shallower, causing bound levels to approach and eventually cross the dissociation threshold. As a result, retaining the spectral interval defined at the smallest $C_{12}$ value leads to a progressive reduction in the number of bound states within the selected window, some of which are replaced by discretized continuum states not considered here. This explains the empty lower right part of Fig.~\ref{fig:E_C12}, upper panel.

A characteristic pattern emerges in the calculated spectra. As $C_{12}$ is increased, manifolds of bound states shift toward the dissociation limit while maintaining their relative structure. These manifolds can be interpreted as {}``rovibrational manifolds" as they include 14 bound level, same as the number of potential wells included in the calculation.
This observation demonstrates that the long-range part of the interaction largely determines the structure of the spectrum near dissociation, while the short-range parameter mainly shifts the overall position of the rovibrational manifolds.

Within each rovibrational manifold, several states exhibit a relatively weak dependence on the value of $C_{12}$, as illustrated in the middle panel of Fig.~\ref{fig:E_C12}. These states typically possess a dominant $s$-wave character and are therefore expected to play a major role in the formation of broad Feshbach resonances.
Focusing on these states, and using available experimental data~\cite{exp-C6} to calibrate $C_{12}$, provides a natural and physically relevant strategy. As already mentioned, we consider the experimentally measured energy of the last bound state at $B = 8.795~\mathrm{G}$, located at $E_\mathrm{exp}=-1.970~\mathrm{MHz}$ relative to the dissociation threshold corresponding to the $(m_1=-8,m_2=-8)$ channel. This experimental energy is shown in the lower panel of Fig.~\ref{fig:E_C12} as a horizontal dashed line.

For each rovibrational manifold, we identify two intersection points between the slowly varying bound-state energies and this experimental reference dashed line. For each of these candidates, we extract the corresponding values of $C_{12}$, the $s$-wave fraction of the state, and the depth of the ground adiabatic potential and its number of bound states. These results are summarized in Table~\ref{tab:calibration}.

Remarkably, the two identified solutions exhibit very similar characteristics across successive rovibrational manifolds. This observation further supports the conclusion that the structure of the spectrum near the dissociation threshold is primarily governed by long-range interactions. In contrast, the short-range parameter $C_{12}$ mainly induces a global shift of the rovibrational manifolds: as $C_{12}$ decreases (corresponding to deeper potentials), additional manifolds appear while preserving their internal structure and composition.

\begin{table}[]
    \centering
    \caption{Calibration of the short-range parameter $C_{12}$ based on the experimental position of the last bound state at $B = 8.795\,\mathrm{G}$. For each identified solution, we report the corresponding value of $C_{12}$, the $s$-wave fraction of the state.}
    \begin{tabular}{cccc}
         \hline \hline
         \multirow{2}{*}{$C_{12}$ ($\times 10^8$ a.u.)} & \% of  & $E_\mathrm{depth}$  & Number of  \\
         &($-8,-8$, s-wave)&(cm$^{-1}$)&Bound-States\\
         \hline \hline
         $2.57542$  &$85.97816$&$1091$& 72\\
         $2.65016$  &$26.40278$ &$1051$&71 \\
         \hline
         $2.68690$ &$86.18674$&$1046$&71\\
         $2.76622$ &$26.99384$ &$1016$&70\\
         \hline
         $2.80512$ & $86.3536$ &$1002$&70 \\
         $2.88927$ &$27.58669$&$973$&69\\
         \hline\hline
    \end{tabular}
    \label{tab:calibration}
\end{table}

Finally, it is worth mentioning that, even if the results are very alike from one manifold to the next, we observe in our tests (not shown here) that a dramatic change in $C_{12}$ coefficient, which would for example reduce the depth by several orders of magnitude, deteriorates the overall agreement with experimental results \cite{exp-C6}.

We note again that the calibration point is not unique: any measured energy of the halo branch, far from avoided crossings, can be used. To assess the sensitivity of the procedure to this choice, we repeated the calibration at $B = 13.15$~G, another field at which the same level was measured \cite{exp-C6}, and obtained $C_{12} = 2.68784\times10^{8}$~a.u., i.e.~a relative change of $3.5\times10^{-4}$. This is more than two orders of magnitude smaller than the interval in $C_{12}$ separating two successive rovibrational manifolds (Table~\ref{tab:calibration}). The calibration is therefore insensitive to which point of the halo branch is used. All the results presented below use the calibration at $B = 8.795$~G, while thoes of Ref.~\cite{exp-C6} use the one at 13.15~G.

\section{Zeeman diagrams}
\label{Sec:zeeman}

\begin{figure*}[t]
    \centering
    \includegraphics[scale=0.6]{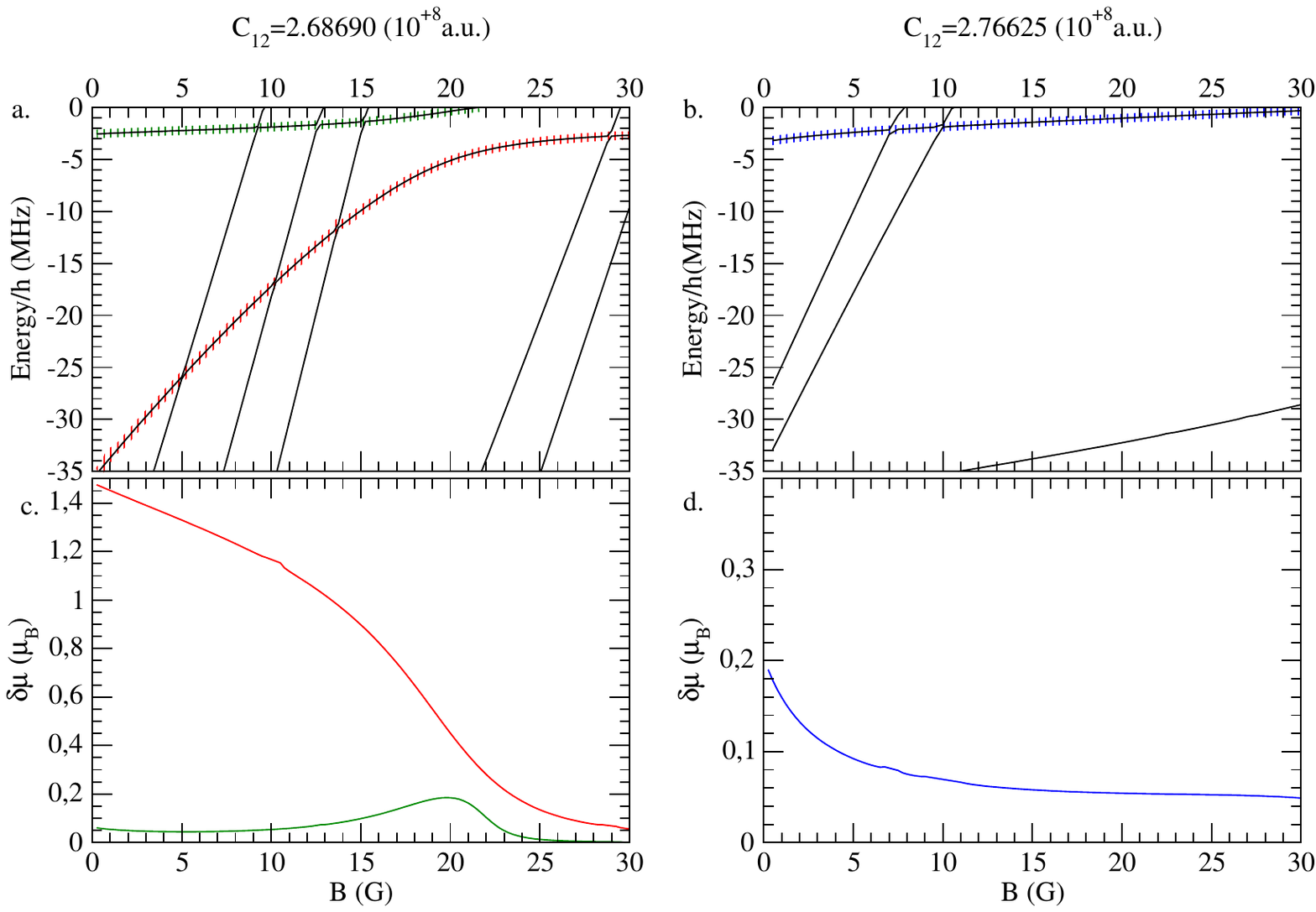}
    \caption{Zeeman diagrams obtained for two values of the short-range coefficient: (a) $C_{12} = 2.68690 \times 10^{8}$ a.u. and (b) $C_{12} = 2.76625 \times 10^{8}$ a.u. In panel (a), a hatched region highlights a prominent avoided crossing, with the upper branch corresponding to halo state shown in green and the lower branch in red. In panel (b), the weakly varying halo state is highlighted by a blue hatched region. Panels (c) and (d) display the corresponding differential magnetic moments $\delta\mu$ for the two cases. In panel (c), the color coding follows that of panel (a): green corresponds to the upper branch of the avoided crossing, and red to the lower branch. In panel (d), the differential magnetic moment associated with the halo state is shown in blue.}
    \label{fig:Zeeman+mag_mom}
\end{figure*}

Following the conclusions of the previous section, we choose here two values of the short-range coefficient, both calibrated at $B = 8.795$~G: $C_{12} = 2.68690 \times 10^{8}$ a.u.~and $C_{12} = 2.76625 \times 10^{8}$ a.u.~corresponding to potentials with a number of bound states comparable with what is predicted in \cite{petrov_anisotropy-induced_2012}. For each case, we perform bound-state calculations while varying the external magnetic field in the range $0.25$–$30$ G. This procedure yields the corresponding Zeeman diagrams shown in Fig \ref{fig:Zeeman+mag_mom} (a) and (b), respectively.
Moreover, using the eigenvectors expressed in the partially coupled basis of Eq.~\eqref{coupled_to_uncoupled}, we calculate the differential magnetic moment $\delta\mu$ between the magnetic moment of the lowest asymptote $\mu_\mathrm{at}$ and the one of the molecular bound level $\mu_\mathrm{mol} = -g_J\mu_B \langle m_{12}\rangle$, which gives
\begin{equation}
  \delta\mu = \mu_\mathrm{at}-\mu_\mathrm{mol}
    = g_J\mu_B (\langle m_{12}\rangle+16 ) 
\end{equation}
presented in panels (c) and (d) of Fig.~\ref{fig:Zeeman+mag_mom}. 
Here, $g_J = g_1 = g_2$ is the Land\'e $g$-factor identical for both atoms.

Both Zeeman diagrams indeed show bound levels with a low magnetic field dependence, crossing levels with a (much) larger field slope.

In this respect, $\delta \mu$ is flatter at low fields ($B<10$~G) for the upper level, and at high fields ($B>25$~G) for the lower level, once the upper level has gone into the continuum (at approximately $21$ G), and so once no interaction between the two curves exists.

On the other hand, the Zeeman diagram corresponding to $C_{12} = 2.76625 \times 10^{8}$ a.u., shown in Fig.~\ref{fig:Zeeman+mag_mom} (b), does not exhibit such a broad avoided crossing. As a result, the slowly varying halo state dissociates at a higher magnetic field. Although its behavior is not dictated by a broad avoided crossing, the corresponding $\delta\mu$ does vary, particularly at low fields where other bound levels lie only a few MHz lower. Still, this variation is less pronounced than the one seen in Fig.~\ref{fig:Zeeman+mag_mom} (c). This indicates that these curves still interact with each other through dipolar interactions. After the last avoided crossing, around 10~G, $\delta\mu$ becomes relatively constant until the halo state dissociates. The spectroscopic measurements of Ref.~\cite{exp-C6} settle this choice in favor of Fig.~\ref{fig:Zeeman+mag_mom}(a): the broad avoided crossing obtained with $C_{12} = 2.68690 \times 10^{8}$~a.u.~is observed experimentally, and this value of $C_{12}$ is the one retained in the remainder of this work.

In both Zeeman diagrams, the steep curves are not fully converged and require a larger basis set. Consequently, their positions are not physically reliable, which is why we do not analyze their magnetic moments. This point will be discussed in Sec.~\ref{sec:convL}.


\section{Influence of the anisotropic van der Waals coefficient}
\label{Sec:anisotropy}

As discussed in Sec.~\ref{Sec:long_range}, the anisotropic van der Waals coefficient obtained in our calculation is nearly an order of magnitude smaller than the value reported in Ref.~\cite{maier_emergence_2015} and used in Refs.~\cite{makrides_fractal_2018, augustovicova_manifestation_2018, mccann_magnetic_2021}. It is thus the least constrained parameter of our long-range Hamiltonian, and we treat it in this section as a tunable parameter of the model, by introducing a scaled anisotropic van der Waals coefficient
\begin{equation}
  \tilde{C}_{6,02} = k \, C_{6,02} \,,
  \label{eq:kscaling}
\end{equation}
where $C_{6,02} = -5.205$~a.u.~is our  ``3~conf'' value (Table~\ref{tab:pola-c6}), so that $k=1$ denotes the present work, the isotropic coefficient being kept at $C_{6,00} = 2250$~a.u. Since $\Delta C_6 \simeq 4.2 \, |C_{6,02}|$, the literature values quoted in Sec.~\ref{Sec:long_range} translate into $k = 0.63$ for our ``2~conf'' method \cite{li_anisotropic_2017}, $k \simeq 1.1$ for Ref.~\cite{petrov_anisotropy-induced_2012}, and $k \simeq 8.5$ for Ref.~\cite{maier_emergence_2015} and the works using it \cite{makrides_fractal_2018, augustovicova_manifestation_2018, mccann_magnetic_2021}.

Changing $k$ shifts the whole set of rovibrational manifolds, so that the calibration of Sec.~\ref{Section_Calibration} has to be repeated for each $k$. To give an idea of the effect, we compare the reference case $k = 1$ with $k = 0.8$, both calibrated at $B = 8.795$~G. We obtain $C_{12} = 2.68397 \times 10^{8}$~a.u.~for $k = 0.8$, against $2.68690 \times 10^{8}$~a.u.~for $k = 1$, a relative change of $1.1 \times 10^{-3}$, about forty times smaller than the interval separating two successive rovibrational manifolds (Table~\ref{tab:calibration}). The corresponding Zeeman diagrams are those of Fig.~\ref{fig:Zeeman+mag_mom}(a) for $k = 1$ and of the upper panel of Fig.~\ref{fig:lmax} for $k = 0.8$, the latter being used as an example in Sec.~\ref{sec:convL}. They share the same structure, but the halo state reaches the dissociation limit at a lower field for $k = 0.8$, between $20.5$ and $21$~G, than for $k = 1$, at about $21.5$~G. Since a single measured energy is reproduced for any $k$ by construction, the anisotropy is encoded in the field dependence of the halo state, and $k$ can be adjusted on a field-resolved set of binding energies. This is done in Ref.~\cite{exp-C6}, where both the low-anisotropy values ($k \lesssim 1.1$) and the large anisotropy of Ref.~\cite{maier_emergence_2015} ($k \simeq 8.5$) are confronted with $43$ binding energies of $^{162}$Dy$_2$ measured between $0$ and $30$~G.


\section{Partial wave convergence}
\label{sec:convL}

The dipolar interactions of Sec.~\ref{Sec:long_range} couple a large number of partial waves, so that the basis must be truncated at some $\ell_{\mathrm{max}}$. In this section we examine what this truncation costs, taking $k = 0.8$ as an example. Adding partial waves changes the whole near-threshold spectrum, so the absolute position of a given rovibrational manifold depends on $\ell_{\mathrm{max}}$. This is not a limitation: repeating the calibration of Sec.~\ref{Section_Calibration} for each basis set transfers the shift into the short-range coefficient. We obtain $C_{12} = 2.68397 \times 10^8$, $2.6864 \times 10^8$ and $2.685 \times 10^8$~a.u.~for $\ell_{\mathrm{max}} = 4$, $6$ and $8$ respectively, a spread of $2.4 \times 10^{5}$~a.u., i.e. less than $0.1\,\%$ and nearly fifty times smaller than the interval in $C_{12}$ separating two successive rovibrational manifolds (Table~\ref{tab:calibration}). This spread is the uncertainty that the truncation of the partial-wave basis places on $C_{12}$, and it is small enough that the three bases describe the same physical manifold.

\begin{figure}[h!]
    \centering
    \includegraphics[scale=0.45]{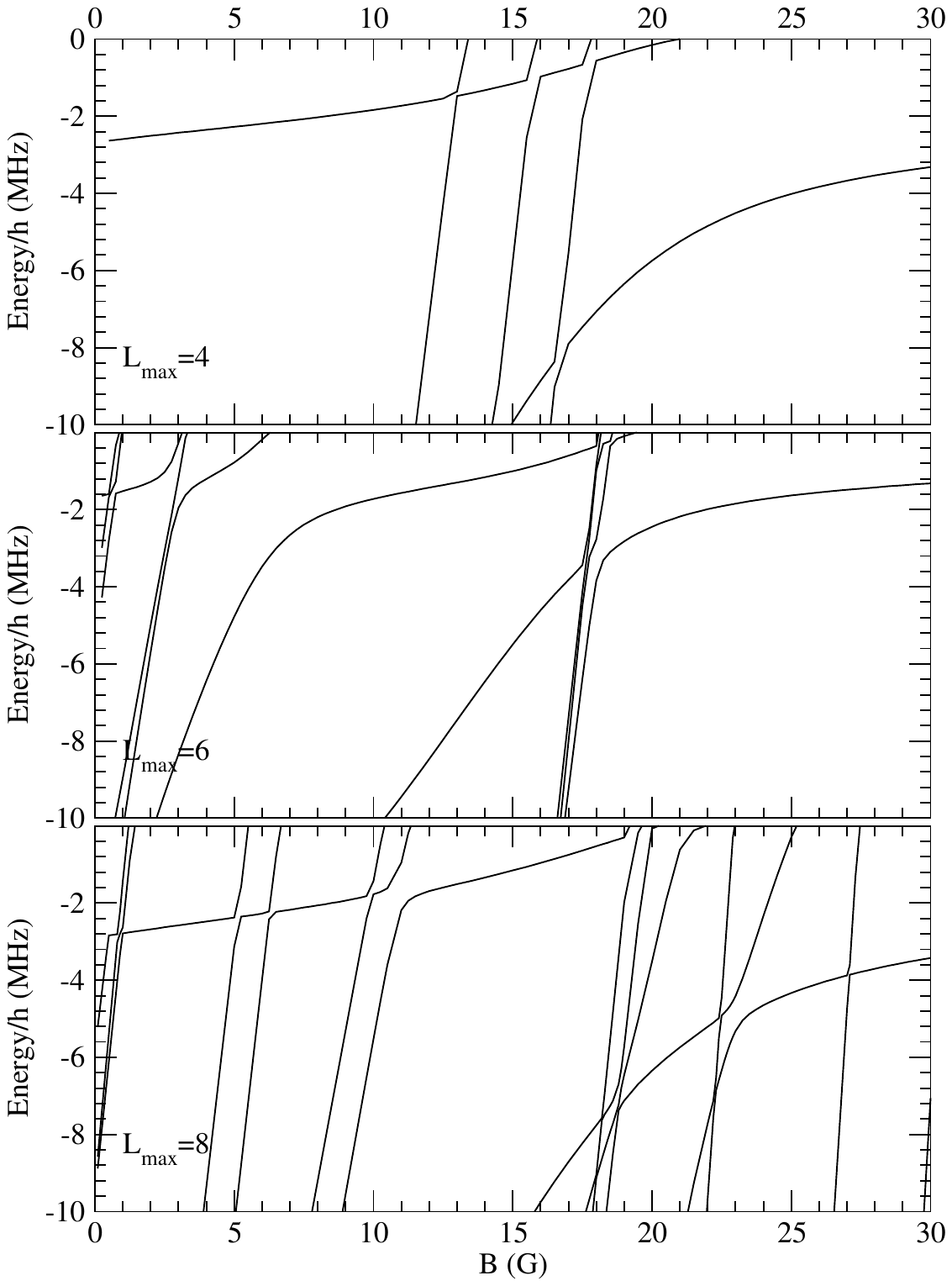}
    \caption{Zeeman diagrams obtained for $k = 0.8$ and three different values of $\ell_{\mathrm{max}}$, each with $C_{12}$ recalibrated at $B = 8.795$~G: upper panel, $\ell_{\mathrm{max}} = 4$ with $C_{12} = 2.68397 \times 10^{8}$ a.u.; middle panel, $\ell_{\mathrm{max}} = 6$ with $C_{12} = 2.6864 \times 10^{8}$~ a.u.; lower panel, $\ell_{\mathrm{max}} = 8$ with $C_{12} = 2.685 \times 10^{8}$~a.u..}
    \label{fig:lmax}
\end{figure}

Once recalibrated, the halo state is essentially unchanged from one basis to the next, as shown in Fig.~\ref{fig:lmax}. Its binding energy and the field at which it reaches the dissociation limit remain very similar in the three cases, and the broad avoided crossing with the lower branch discussed in Sec.~\ref{Sec:zeeman} persists throughout. What varies with $\ell_{\mathrm{max}}$ is not the halo branch itself but the steep levels that cross it.

This is expected, and it does not improve with a larger basis. Each additional partial wave introduces potential wells associated with higher $m_1+m_2$ values, hence new steep levels in the near-threshold region. Enlarging the basis therefore converges the steep states already present while simultaneously bringing new, unconverged ones into the same energy window. The avoided crossing near $5$~G in the $\ell_{\mathrm{max}} = 6$ panel of Fig.~\ref{fig:lmax} is an example of such a feature, which is absent from the other two bases and should not be given physical meaning. We also note that these steep levels come in bunches rather than individually, which reflects the rovibrational manifold structure discussed in Sec.~\ref{Section_Calibration}. For any comparison with experiment, the field intervals where the calculation predicts such crossings must therefore be excluded, as is done in Ref.~\cite{exp-C6}.

Between the crossings, by contrast, the halo branch is converged. The reason is its composition: the state is dominated by the $\ell = 0$ entrance channel $(m_1 = -8, m_2 = -8)$, which belongs to the basis from $\ell_{\mathrm{max}} = 4$ on, the higher partial waves contributing only through small admixtures whose effect on the energy is absorbed by the recalibration of $C_{12}$. A basis truncated at $\ell_{\mathrm{max}} = 4$ is thus insufficient to locate the closed-channel levels individually, but it already describes the open-channel-dominated halo state, which is the object compared with spectroscopy in this work and in Ref.~\cite{exp-C6}. The $\ell_{\mathrm{max}}$ study is carried out at $k = 0.8$, but its conclusion does not rest on that particular value. At $k = 1$ the halo state still carries $86\,\%$ of $(m_1 = -8, m_2 = -8)$ $s$-wave character at $\ell_{\mathrm{max}} = 4$ (Table~\ref{tab:calibration}), so that the same reasoning applies to the reference case.

\section{Conclusion}

In this article, we have presented calculations of the very weakly-bound levels of the ultracold $^{162}$Dy$_2$ molecule, close to its lowest dissociation threshold. We focus on the so-called halo states, whose energy relative to dissociation weakly evolves as a function of the external magnetic field. Such states play an important role in the broad Feshbach resonances observed in ultracold collisions of Dy atoms.

For all the magnetic fields considered in this study, we compute bound level energies and eigenvectors using a mapped Fourier grid Hamiltonian method, well suited for rovibrational levels of very large amplitude. We show that, despite the strong anisotropic dipolar and van der Waals interatomic interactions that couples numerous partial waves, those halo states can be well described with a limited number of partial waves, due to their dominant s-wave character.

The potential energy between the two atoms is split into two regions of interatomic distances. In the long-range region, interactions between atoms and with the external field are treated in detail, with special attention on the controversial anisotropic van der Waals coefficient. In the short-range region, based on our knowledge of the bonding of lanthanide atoms, we assume an isotropic repulsive interaction parametrized by a single Lennard-Jones $C_{12}$ coefficient, calibrated using an experimental energy \cite{exp-C6}. We observe that, when plotted versus the $C_{12}$ coefficient, energies of the high-lying rovibrational levels show a pattern that periodically reproduces, which confirms the predominance of long-range interactions on those high-lying levels. 

Focusing on the expected halo state, we plot its Zeeman diagrams for two different $C_{12}$ coefficients, hence confirming its halo character. For one of the $C_{12}$ values, we show that this state dissociates more quickly with increasing field, due to a large avoided crossing with another s-wave dominated level. The measurements of Ref.~\cite{exp-C6} favor this scenario. That study also shows that our small anisotropic $C_6$ coefficient, compared to some literature values, allows for reproducing bound-level energy measurements.

Reference \cite{exp-C6} demonstrates the relevance of our parametrization with one or a few constants, of the numerous potential-energy curves correlated to the lowest asymptote of lanthanide atom pairs. Here, we take the simplest scheme, namely the Lennard-Jones one based on a single parameter $C_{12}$. In future works, we plan to use the Tang-Toennies functional form \cite{tang_improved_1984}, depending on two short-range parameters. This approach is appropriate for weakly-bound molecules like lanthanide dimers, and it was successfully used to fit the ground potential-energy curve of CsYb \cite{guttridge_two-photon_2018}. This approach can be applied to other homonuclear pairs like Er$_2$, as well as heteronuclear pairs like ErDy \cite{trautmann_dipolar_2018} or DyK \cite{soave_optically_2023}.

\section*{Acknowledgments}
For the purpose of open access, the authors have applied a CC-BY public copyright licence to any Author Accepted Manuscript (AAM) version arising from this submission.
Calculations have been performed using HPC resources from the DNUM CCUB (Centre de Calcul de l’Universit\'e de Bourgogne). This project was provided with computing HPC and storage resources by GENCI at IDRIS thanks to the grant 2026-AD010917631 on the supercomputer Jean Zay's CSL partition. This research was funded by the Agence Nationale de la Recherche (ANR) under project ANR-24-CE30-7961.


%

\end{document}